\documentclass[
reprint,
prb,
 amsmath,amssymb,
 aps,
]{revtex4-2}

\usepackage{graphicx}%
\usepackage{dcolumn}%
\usepackage{bm}%
\newcommand*{\ecircacute}{\leavevmode\rlap{\raisebox{0.36ex}{\kern0.17em\'{}}}\^e}

\begin{document}

\title{Gauge Fluctuations and Excitonic Instabilities of Two-Component Composite Fermi Liquids}%

\author{N. E. Bonesteel}
\affiliation{Department of Physics, Florida State University, Tallahassee, FL 32306, USA}
\affiliation{National High Magnetic Field Laboratory, Tallahassee, FL 32310, USA}
\affiliation{FSU Quantum, Florida State University, Tallahassee, FL 32310, USA}

\begin{abstract}
The effects of Chern-Simons gauge fluctuations on exciton condensation of composite fermions (CFs) in two-component CF liquids are studied within the random phase approximation (RPA).  We consider the cases of (i) two coupled CF liquids formed from half-filled (Chern number $C=1$) Landau levels, and (ii) coupled $C=1$ and $C=-1$ CF liquids, relevant, possibly, to a state observed in tMoTe$_2$ in zero field.  In the model used here the two cases differ only in the sign of one Chern-Simons term, and so can be treated on an equal footing.  The correlation energy as a function of CF exciton order parameter is calculated within the RPA in both cases, following earlier work on case (i) in which the phase of the order parameter is held fixed, and seen, in this approximation, to suppress exciton condensation.  Unlike for interlayer BCS pairing of CFs, the two cases are qualitatively similar.  In both cases a collective mode appears, as found in the earlier work, whose frequency diverges at long wavelengths, leading to a singular energy cost.  We show that this divergence is an artifact of holding the phase of the order parameter fixed, which is not gauge invariant and does not conserve the difference in particle number between the two components.  To determine the net effect of gauge fluctuations, the phase must be allowed to fluctuate.
\end{abstract}

\maketitle

\section{Introduction}

Composite fermion theory provides a unified view of a wide range of fractional quantum Hall phenomena \cite{jain89,jainbook}. In this theory, the half-filled ($\nu=1/2$) Landau level can form a metal of composite fermions, electrons bound to an even number of flux quanta moving in zero effective magnetic field \cite{halperin93}.  The resulting composite Fermi liquid (CFL) can be viewed as a parent state for fractional quantum Hall states, which appear as integer quantum Hall states of these new particles \cite{jain89}.  In addition, the CFL Fermi surface can become unstable within a half-filled Landau level, notably to $p$-wave BCS pairing corresponding to the formation of an incompressible Moore-Read state \cite{moore91,read00_green}, as may occur for the $\nu=5/2 = 2+1/2$ state. 

The possible instabilities of the CFL Fermi surface become richer in the case of multiple components.  An important example with a long history is the $\nu=\frac12+\frac12$ quantum Hall bilayer (for a review, see \cite{Eisenstein14}), in which the layer index provides a new quantum number (we make the simplifying assumption that spin is fully polarized).  In this system two parallel two-dimensional electron gases each have filling fraction $\nu=1/2$. If interlayer tunneling can be ignored, the only coupling between the layers is due to interlayer Coulomb repulsion. 

In this bilayer system, as the ratio of the layer spacing to the magnetic length is reduced, an incompressible quantum Hall state forms.   If viewed in terms of composite fermion theory, when the layers are well separated each layer contains a CFL, and we can refer to the system as a CFL$-$CFL system.   In the opposite limit, as the layers are brought together, the state is the Halperin (1,1,1) state \cite{Halperin83}, or equivalently an exciton condensate of electrons \cite{moon95,Eisenstein04}, as observed in GaAs bilayers \cite{murphy94,Spielman00} and in double-layer graphene \cite{liu22}.  In the language of composite fermions, it appears that the observed bilayer quantum Hall state can be viewed as an interlayer paired BCS state of composite fermions in the $p$-wave ($p_x + i p_y$) channel \cite{moeller08,moeller09,Sodemann17,isobe17,lotric24}.  

It is interesting to note that the fluctuations of the Chern-Simons gauge field, which emerge from the composite fermion description, strongly favor such interlayer pairing \cite{bonesteel93,bonesteel96,deng24}.  An alternative condensed state has also been proposed, an exciton condensate of composite fermions, rather than electrons \cite{alicea09}.  In this case, a calculation in which the phase of the order parameter is held fixed found that the gauge fluctuations tend to inhibit the instability, but the effect is only logarithmically singular \cite{cipri14}.  As shown here, this singularity is an artifact of holding the phase fixed.  We nevertheless expect that gauge fluctuations only modify the interaction strength required for the instability, and possibly the nature of the transition, and do not eliminate it.  One reason this exciton condensate of composite fermions has not been seen may be that the singular pairing instability ensures that the composite fermion Fermi surface becomes unstable to an interlayer paired state, thus blocking composite fermion exciton condensation.

Two-dimensional van der Waals moir\'e materials allow new levels of engineering and control of electronic band structures.  This has led to the observation of fractional quantum anomalous Hall states in fractionally filled Chern bands in the absence of a magnetic field \cite{Xu23,cai23,park23,lu24,zeng23_fci}.   
Like their more conventional counterparts, these states may again be associated with a compressible state of a half-filled Chern band, also referred to as a CFL, an idea for which there is numerical and theoretical support \cite{goldman23,dong23}, as well as experimental indications \cite{park23}.  While the understanding of this state is in its infancy, it seems likely that it can again be viewed as a parent state from which fractionalized states appear, as in the conventional fractional quantum Hall effect.  Given the added complication of valley and spin quantum numbers, the possibility of multicomponent CFL states and a variety of different instabilities, both to BCS pairing, as in \cite{bonesteel96}, and Stoner/excitonic, as in  \cite{alicea09,shi24,zhang18,myersonjain23,zhang24}, is present.

\begin{figure}[t]
\begin{picture}(0,0)           
    \put(-120,-20){(a)}
   \put(-120,-70){(b)}  
   \put(-120,-127){(c)}%
  \end{picture} 
\hskip .6in\includegraphics[width=3in]
{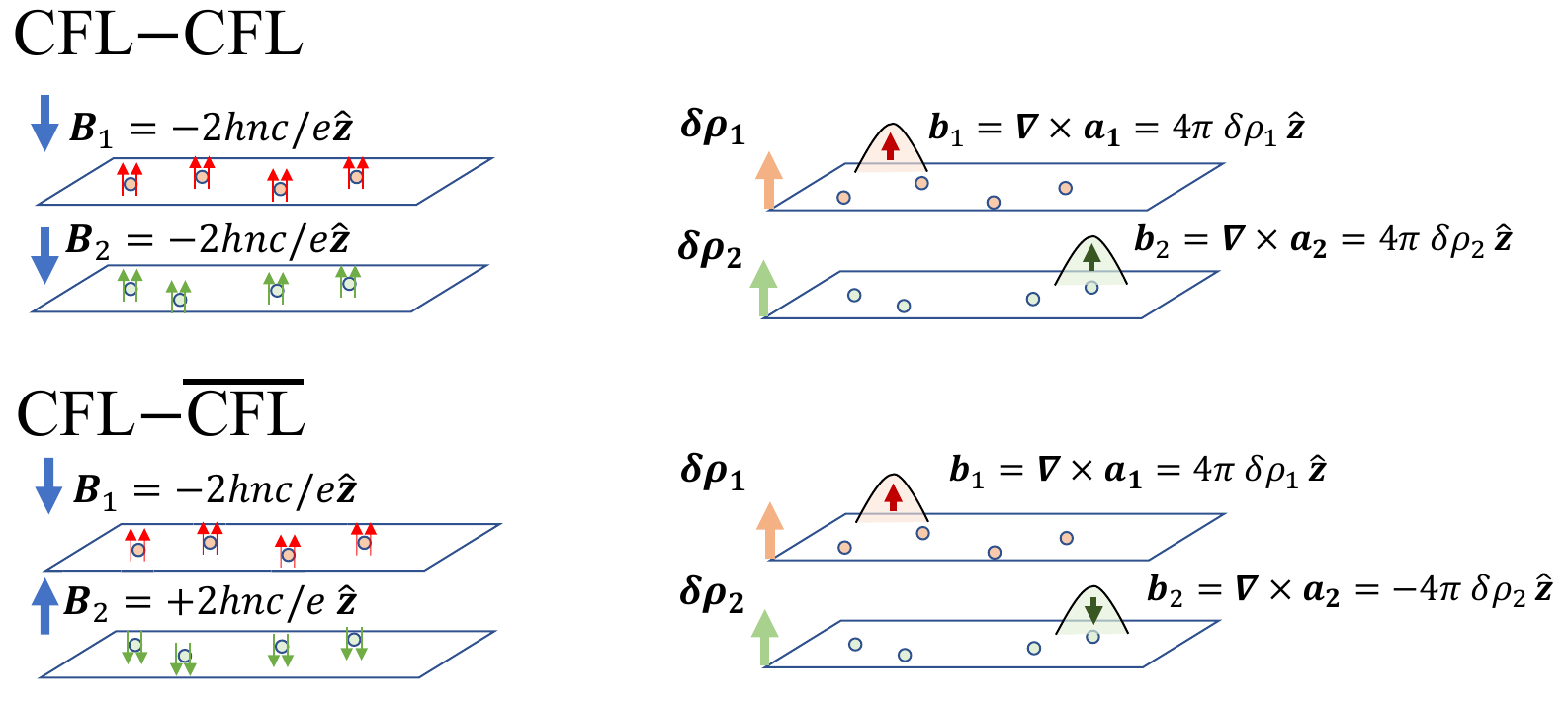}\\
\vspace{.1in}
\vspace{-.16in}\hskip .6in\begin{picture}(216.8,44)
  \put(1.7,0){\includegraphics[scale=0.2838,trim=20 140.64 10 12,clip]{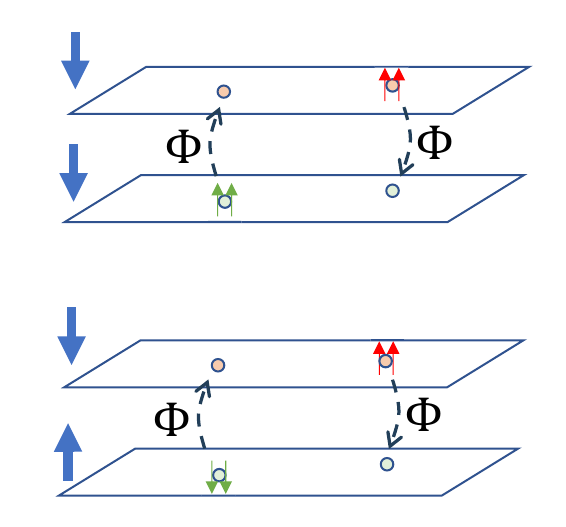}}
  \put(103.1,0){\includegraphics[scale=0.2838,trim=20 9.64 10 144,clip]{figures/bilayer_ec_v2.pdf}}
  \put(2,33){\fontsize{8.2}{10}\selectfont CFL$-$CFL}
  \put(103.5,33){\fontsize{8.2}{10}\selectfont CFL$-{\overline{\rm CFL}}$}
\end{picture}\\
\caption{\label{fig1} Flux attachment schemes and exciton condensation for CFL$-$CFL/${\overline{\rm CFL}}$ systems.  (a) CFL$-$CFL flux attachment; (b) CFL$-{\overline{\rm CFL}}$ flux attachment.  Left: applied field (blue arrows) and attached flux.  Right: Chern-Simons magnetic field ${\bf b} = \nabla \times {\bf a}$ associated with a density fluctuation $\delta\rho$ in each layer. 
(c) Exciton condensation phases for CFL$-$CFL (left) and CFL$-{\overline{\rm CFL}}$ (right), characterized by order parameter $\Phi$ (assumed real here) that corresponds to coherent tunneling of composite fermions between the layers.}
\end{figure}

Evidence for a fractional quantum spin Hall effect in twisted bilayer MoTe$_2$ \cite{kang24} suggests the possibility of a new kind of fractional state with no analogue in the usual fractional quantum Hall world.  More recent measurements on the same system show an anomalous Hall response with magnetic hysteresis at low magnetic fields, indicating that time-reversal symmetry is spontaneously broken \cite{kang25}.  The nature of this state, including whether it is valley polarized, remains unsettled.  If it is not, a natural starting point for describing this system is a pair of half-filled bands with opposite Chern numbers, related by time reversal, each forming a composite Fermi liquid.  Following Shi {\it et al.}~\cite{shi24}, we refer to this as a CFL$-{\overline{\rm CFL}}$ system.  Whether or not this applies to MoTe$_2$, such a system is of interest in its own right, and may be realized elsewhere.  For such bands, condensation of electronic intervalley excitons is obstructed by the opposite Chern numbers: the exciton order parameter cannot be uniform and must contain vortices \cite{Bultinck20,kwan22,kwan25}.  In this CFL$-{\overline {\rm CFL}}$ system, the singular interlayer pairing attraction becomes repulsive in the Cooper channel \cite{zhang18,zhang24,shi24}, suggesting this system is not subject to such a pairing instability.  This opens the door to the possibility of an exciton condensate of composite fermions, a state which has been proposed in \cite{zhang18,myersonjain23,zhang24,shi24}.  In the picture of \cite{zhang24}, this state is a liquid of the vortices which frustrate the electronic exciton condensate.  Given the important role gauge fluctuations appear to have played in determining which instabilities a multicomponent CFL is subject to, it is important to determine what the effect of the gauge fluctuations is on the formation of such an exciton condensate, and if it differs significantly from the CFL$-$CFL case.

In the present work, we apply the same approximation as in \cite{cipri14} to the CFL$-{\overline{\rm CFL}}$ case.  This allows us to compare the effect of gauge fluctuations on exciton condensation of composite fermions in the two cases on an equal footing.  We find that within this approximation, apart from some interesting differences in the collective modes, most notably those involving in-phase density fluctuations, the effect of gauge fluctuations on exciton condensation is similar in the two cases, in contrast to interlayer pairing, which gauge fluctuations enhance for CFL$-$CFL \cite{bonesteel93,bonesteel96,deng24} and suppress for CFL$-{\overline{\rm CFL}}$ \cite{zhang18,zhang24,shi24}.  We also point out that the treatment of the out-of-phase gauge fluctuations in \cite{cipri14}, which we follow here, is not gauge invariant.  One of the results of \cite{cipri14} was the appearance of an unusual collective mode whose frequency diverges as $1/q$ as $q \rightarrow 0$.  Here we show that the divergence of this mode, and its logarithmically singular contribution to the correlation energy, which appear in both cases, are artifacts of holding the phase of the exciton order parameter fixed, which violates conservation of the difference in particle number between the two components.

\section{Model}

We use the Halperin-Lee-Read description of the composite Fermi liquid throughout.  While a description in terms of Dirac composite fermions \cite{Son15} makes particle-hole symmetry within a half-filled Landau level explicit, the two descriptions are expected to agree for long-wavelength, low-energy properties \cite{Wang17}.  The formalism and notation follow \cite{cipri14}, where the CFL$-$CFL case was treated, and are extended here to the CFL$-{\overline{\rm CFL}}$ case.  The model analyzed is defined by the Lagrangian density ($\hbar = c = 1$), ${\cal L} = {\cal L}_0 + {\cal L}_{CS} + {\cal L}_{int}$, where the first term is
\begin{eqnarray}
{\cal L}_0 = \sum_{\alpha=\uparrow,\downarrow} \overline{\psi}_\alpha \Bigl(\partial_\tau - i a_0^\alpha   - \frac{1}{2m^*}(\nabla
- i {\bf a}^\alpha)^2 \Bigr) \psi_\alpha.
\label{L0}
\end{eqnarray}
Here $\psi_\alpha$ is the composite fermion field in layer (or valley) $\alpha$ where $\alpha = \uparrow,\downarrow$ is a pseudospin label for the layers or $K$, $K^\prime$ points, $m^*$ is the composite fermion effective mass, and $(a_0^\alpha, {\bf a}^\alpha)$ is the Chern-Simons gauge field experienced by composite fermions in layer $\alpha$.  As in \cite{cipri14}, we take this model to be an effective low-energy theory in which the main role of the Coulomb repulsion within each layer is assumed to be producing the CFLs and setting the value of $m^*$, and the only interaction included explicitly is the interlayer repulsion given below.

The second term is a Chern-Simons term which describes the flux attachment which converts composite fermions to ordinary electrons.  We consider the two flux attachment schemes shown in Figs.~\ref{fig1}(a) and \ref{fig1}(b).  The $+$ case is CFL$-$CFL, the $-$ case is CFL$-{\overline {\rm CFL}}$,
\begin{eqnarray}
{\cal L}^\pm_{CS} &=& \frac{i}{2\pi\lambda} \Bigl( a_0^\uparrow {\hat {\bf z}} \cdot \left(\nabla \times \left({\bf a}^\uparrow - e{\bf A}_{ext}\right)\right)\nonumber \\ &&~~~~~~~~~~~~\pm  a_0^\downarrow {\hat {\bf z}} \cdot\left(\nabla \times \left({\bf a}^\downarrow \mp e{\bf A}_{ext}\right)\right)\Bigr).
\label{LCS}
\end{eqnarray}
We work in the Coulomb gauge for which $\nabla \cdot {\bf a}^\alpha = 0$.   The vector potential for the applied magnetic field is ${\bf A}_{ext}$ with ${\bf B} = \nabla \times {\bf A}_{ext} = -{\bf \hat z}\, 2\pi\lambda n/e$ where $n$ is the electron density per layer, and $\lambda = 2p$, with $p$ an integer, is the number of flux quanta attached to each composite fermion ($\lambda = 2$ for $\nu_{tot}=1$).  The field points in the same direction in both layers for the CFL$-$CFL case and the field is reversed in the $\downarrow$ layer for the CFL$-{\overline {\rm CFL}}$ case.  In that case the opposite fields model the $C = \pm 1$ bands as Landau levels, and no field need be applied.  This idealization leaves out the dispersion, nonuniform Berry curvature and lattice of the actual bands, but keeps their opposite Chern numbers and the separate conservation of particle number in each valley, on which the comparison made here rests.  In the Coulomb gauge, the Chern-Simons gauge degrees of freedom can be taken to be the time component, $a^\alpha_0$, and (in momentum space) the transverse component, $a^\alpha_1({\bf q},\tau) = {\bf {\hat z}} \cdot ({\bf {\hat q}} \times {\bf a}^\alpha ({\bf q}, \tau))$. 

The third term is an interaction term which models short-range interlayer repulsion, ${\cal L}_{int} = u \overline{\psi}_\uparrow\overline{\psi}_\downarrow\psi_\downarrow \psi_\uparrow$ \footnote{With no intralayer interactions, a fully layer-polarized state, with all particles in one component, is an exact ground state of this model for any $u > 0$.  For CFL$-$CFL it belongs to a pseudospin multiplet which includes the Halperin (1,1,1) state; for CFL$-{\overline {\rm CFL}}$ the ground state at equal filling is not known.  Here we assume uniform states with both components equally filled, and use the contact interaction only to drive interlayer coherence of composite fermions.}.  The instability to interlayer coherence driven by this repulsion can be studied by first carrying out a Hubbard-Stratonovich transformation,  
\begin{eqnarray}
u \overline{\psi}_\uparrow\overline{\psi}_\downarrow\psi_\downarrow \psi_\uparrow \rightarrow \frac{1}{u} |\Phi|^2 - \Phi~\overline{\psi}_\uparrow \psi_\downarrow
- \Phi^*~\overline{\psi}_\downarrow \psi_\uparrow.
\label{Lint}
\end{eqnarray}

Here, as in \cite{cipri14}, the Hubbard-Stratonovich field $\Phi$, the exciton order parameter, is taken to be uniform in space and constant in time and acts as a fixed effective interlayer tunneling amplitude for composite fermions (see Fig.~\ref{fig1}(c)).  Taking $\Phi$ real and positive, the system is diagonalized by changing variables to fields which describe composite fermions in symmetric ($S$) and antisymmetric ($A$) interlayer states,
\begin{eqnarray}
    \psi_S = (\psi_\uparrow + \psi_\downarrow)/\sqrt{2},\ \ \ \ \ \psi_A = (\psi_\uparrow - \psi_\downarrow)/\sqrt{2}.
\end{eqnarray}
In momentum space, the dispersions of these states are those of noninteracting particles shifted by $\mp \Phi$, 
\begin{eqnarray}
{\cal E}_{\bf k}^{S} &=& {\cal E}_{\bf k} - \Phi,\ \ \ \ \ \ \ {\cal E}_{\bf k}^{A} = {\cal E}_{\bf k} + \Phi,\label{disp}
\end{eqnarray}
where ${\cal E}_{\bf k} = k^2/(2m^*)$.  With $E_F = k_F^2/(2m^*)$ the Fermi energy and $k_F$ the Fermi wavevector for $\Phi = 0$, the chemical potential at fixed density is $\mu = E_F$ for $\Phi \le E_F$ and $\mu = 2E_F - \Phi$ for $\Phi > E_F$.  The Fermi wavevectors of the $S$ and $A$ bands are then $k_F\sqrt{1 \pm \Phi/E_F}$, respectively, for $\Phi \le E_F$, while for $\Phi > E_F$ the $A$ band is empty and the $S$ band has Fermi wavevector $\sqrt{2}k_F$.

Still at the mean-field level, with the gauge fields $a^\alpha_\mu$ set to 0, the change in the energy density in the presence of a nonzero $\Phi$ is given by
\begin{eqnarray}
\frac{E_S(\Phi)}{\nu_0 E_F^2} = \left\{
\begin{array}{cl}
\left(\frac{1}{g}-1\right)\frac{\Phi^2}{E_F^2},& \Phi < E_F,\\
\left(\frac{1}{g}-1\right)\frac{\Phi^2}{E_F^2} + 
\left(\frac{\Phi}{E_F}-1\right)^2,& \Phi> E_F,
\end{array}\right.
\label{estoner}
\end{eqnarray}
where $\nu_0 = m^*/(2\pi)$ is the density of states and $g = \nu_0 u$ is a dimensionless coupling constant.

This mean-field solution applies equally well to both the CFL$-$CFL and CFL$-{\overline {\rm CFL}}$ systems.  The difference between these two cases appears when the effects of gauge fluctuations are included.  To do this, it is convenient to introduce in-phase and out-of-phase gauge fields
\begin{eqnarray}
a^\pm_\mu = (a^\uparrow_\mu \pm a^\downarrow_\mu)/\sqrt{2}.
\end{eqnarray}
The in-phase gauge fluctuations, $a^+_\mu$, scatter composite fermions from the $S$ band to itself and from the $A$ band to itself.  The out-of-phase gauge fluctuations, $a^-_\mu$, scatter particles from the $S$ band to the $A$ band, and vice versa.

Following \cite{cipri14}, which used an approach introduced by Ubbens and Lee \cite{ubbens94_1} in the context of an effective gauge theory description of the $t$-$J$ model, the fermions are then integrated out for fixed constant $\Phi$, and the resulting effective action is expanded to second order in $a^+$ and $a^-$. In both the CFL$-$CFL and CFL$-{\overline {\rm CFL}}$ cases this expanded action decouples into two sectors, one in which the density fluctuations in the two layers are in-phase ($\rho^+$ sector), and another in which they are out-of-phase ($\rho^-$ sector).  In the CFL$-$CFL case the Chern-Simons term ties $a_0^+$, which couples to the in-phase density, to $a_1^+$, which couples to the in-phase transverse current, and likewise ties $a_0^-$ to $a_1^-$.  In the CFL$-{\overline {\rm CFL}}$ case the sign change in (\ref{LCS}) instead ties $a_0^+$ to $a_1^-$, which couples to the out-of-phase transverse current, and $a_0^-$ to $a_1^+$ (see Appendix \ref{appA}).

Because the decoupling of the gauge fields within the RPA does not coincide with the in-phase and out-of-phase fields $a_\mu^\pm$ for the CFL$-\overline{\rm CFL}$ case, it is convenient to define
\begin{eqnarray} 
   (\tilde a^\pm_{0,{\bf q},n}, \tilde a^\pm_{1,{\bf q},n}) \equiv  (a^{\pm}_{0,{\bf q},n},  a^{\pm/\mp}_{1,{\bf q},n}).
\end{eqnarray}
Here, and throughout, the notation $\pm/\mp$
indicates to take the $\pm$ case for the CFL$-$CFL case and the $\mp$ case for the CFL$-\overline{\rm CFL}$ case.

In both cases, the action has the form
\begin{equation}
S^\pm_{RPA} = \frac{1}{2} \sum_{{\bf q},\omega_n} \sum_{\mu=0,1\atop{\nu=0,1}} 
\tilde a^{\pm^*}_{\mu,{\bf q},n}
[{{{\cal D}^{\pm}}}^{-1}({\bf q},i\omega_n;\Phi)]_{\mu\nu}\,
\tilde a^{\pm}_{\nu,{\bf q},n},
\label{RPA_action}
\end{equation}
where $a^\pm_{0,{\bf q},n} = a^\pm_0({\bf q},i\omega_n)$ and $a^\pm_{1,{\bf q},n} = {\bf{\hat z}} \cdot ({\bf \hat q} \times {\bf a}^\pm({\bf q},i\omega_n))$ are, respectively, the time and transverse components of the gauge fields.

The RPA gauge field propagators for the CFL$-$CFL and CFL$-{\overline {\rm CFL}}$ cases are then defined by
\begin{eqnarray}
{{\cal D}^\pm}^{-1}({\bf q},i\omega;\Phi) &=& \left(\begin{array}{cc} {\cal K}_{00}^{\pm}({\bf q},i \omega;\Phi) & -i q/(2\pi\lambda) \\
i q/(2\pi\lambda) & {\cal K}_{11}^{\pm/\mp}({\bf q},i \omega;\Phi)\end{array} \right),\nonumber 
\label{Dinverseccb}
\end{eqnarray}
which is the inverse of the $2\times 2$ matrix formed by the gauge field propagators evaluated on the imaginary frequency axis, ${\cal D}_{\mu\nu}^{\pm}({\bf q},i\omega_n) = \langle \tilde a^{\pm^*}_{\mu,{\bf q},n} \tilde a^{\pm}_{\nu,{\bf q},n}\rangle$ where $\langle \cdots \rangle = {\cal Z}^{-1}\int D a_0^\alpha a_1^\alpha \cdots e^{-S_{RPA}}$, and $\omega_n = 2n\pi/\beta$ is the $n$th bosonic Matsubara frequency.  

\begin{figure}[t]
\centerline{\hspace{.34in}CFL$-$CFL\hspace{.85in}CFL$-{\overline{\rm CFL}}$}
\begin{picture}(0,0)           
    \put(0,32){\rotatebox{90}{$\rho^+$ SECTOR}}
     \put(0,-72){\rotatebox{90}{$\rho^-$ SECTOR}}%
  \end{picture} 
~~\includegraphics[width=1.3in]{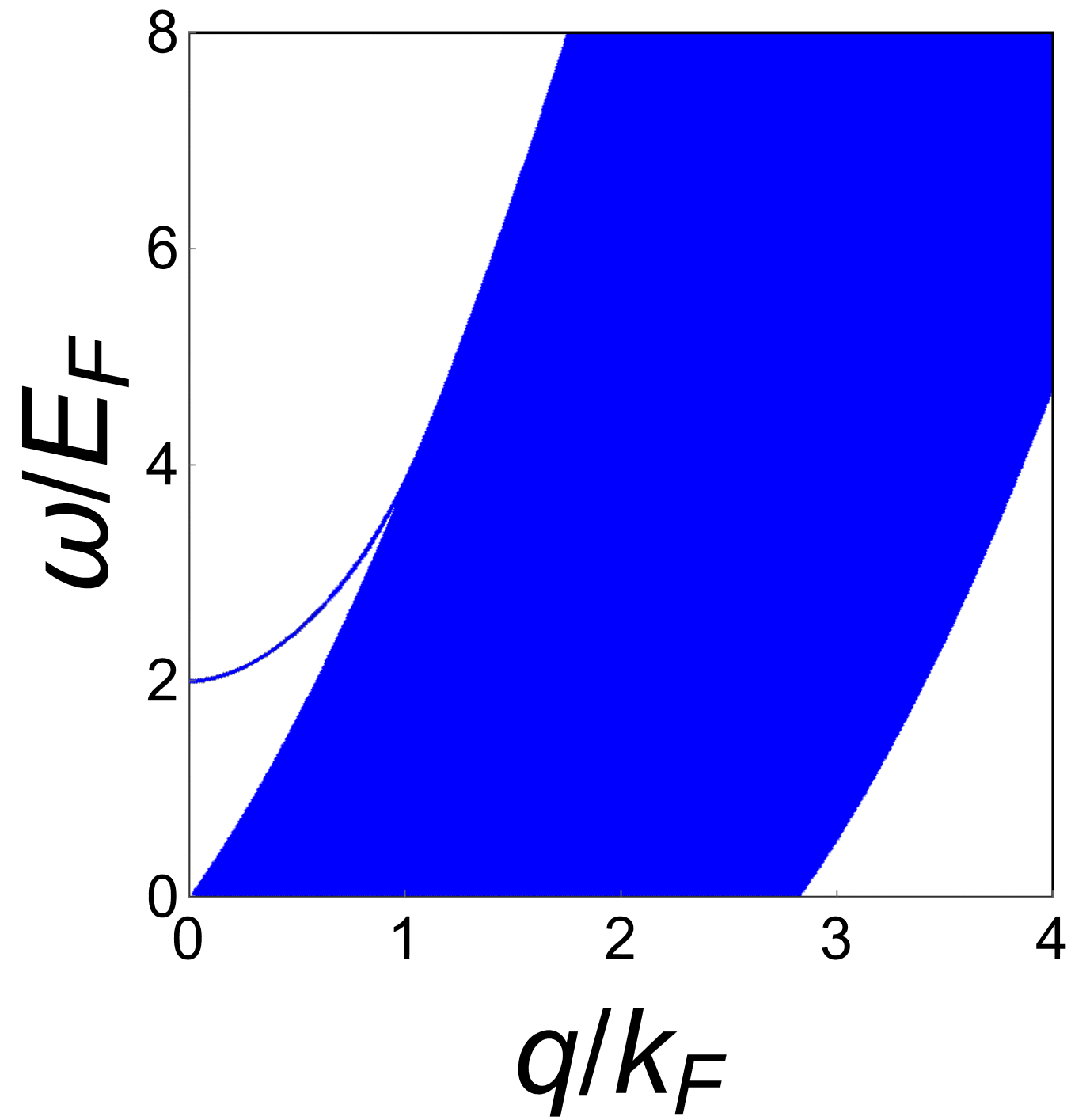}~~
\includegraphics[width=1.3in]{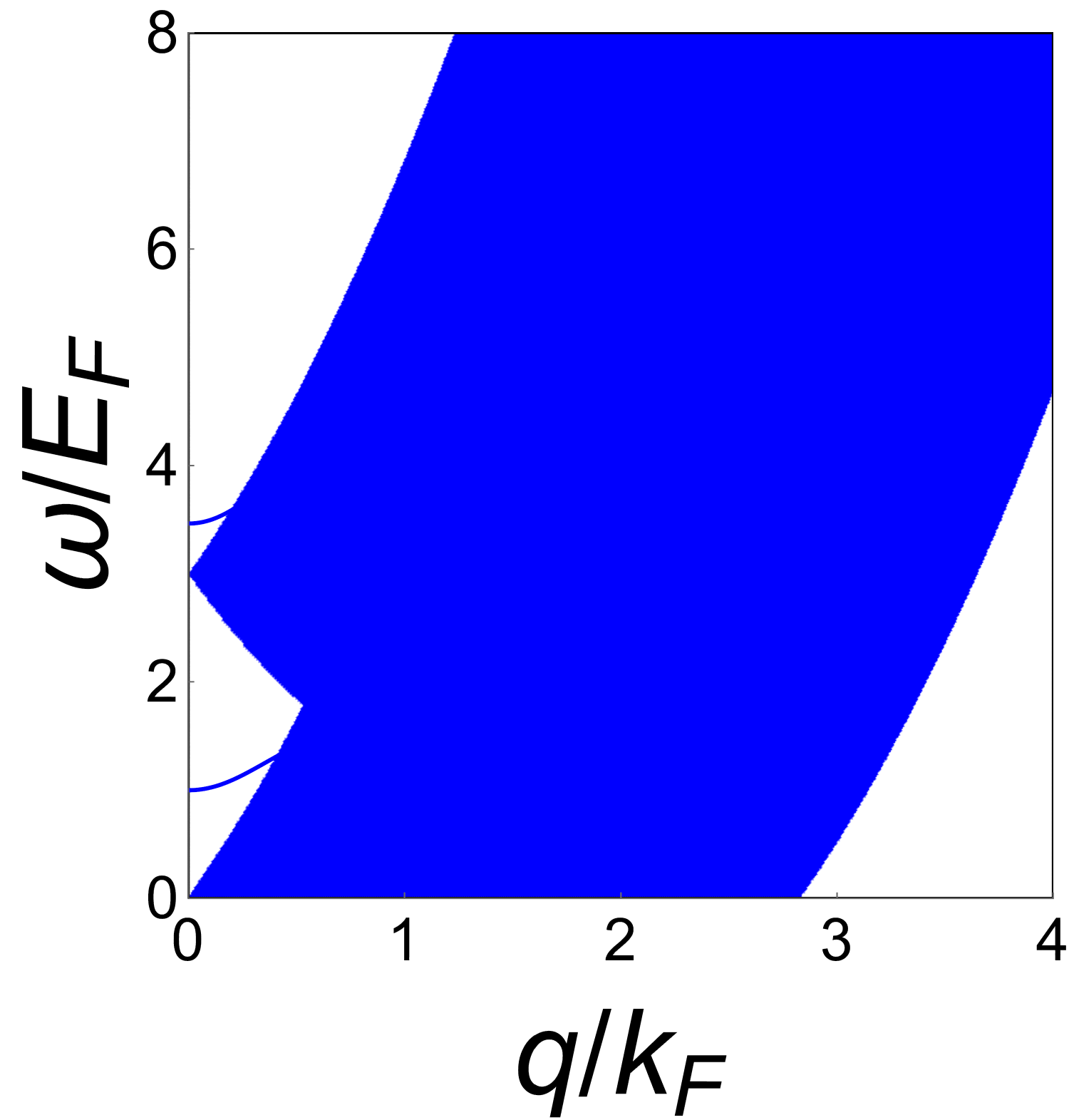}\\ 
~~\includegraphics[width=1.3in]{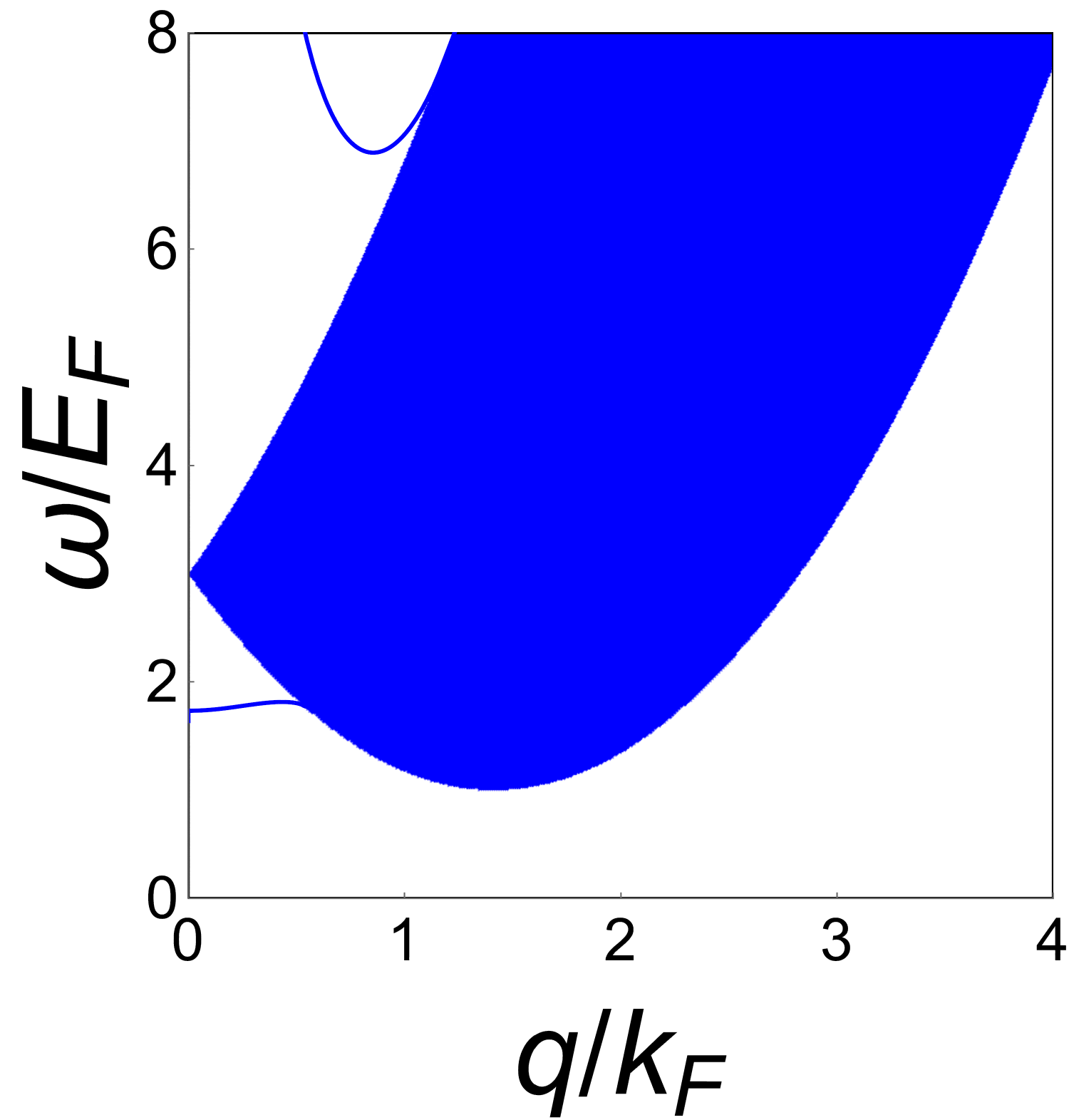}~~
\includegraphics[width=1.3in]{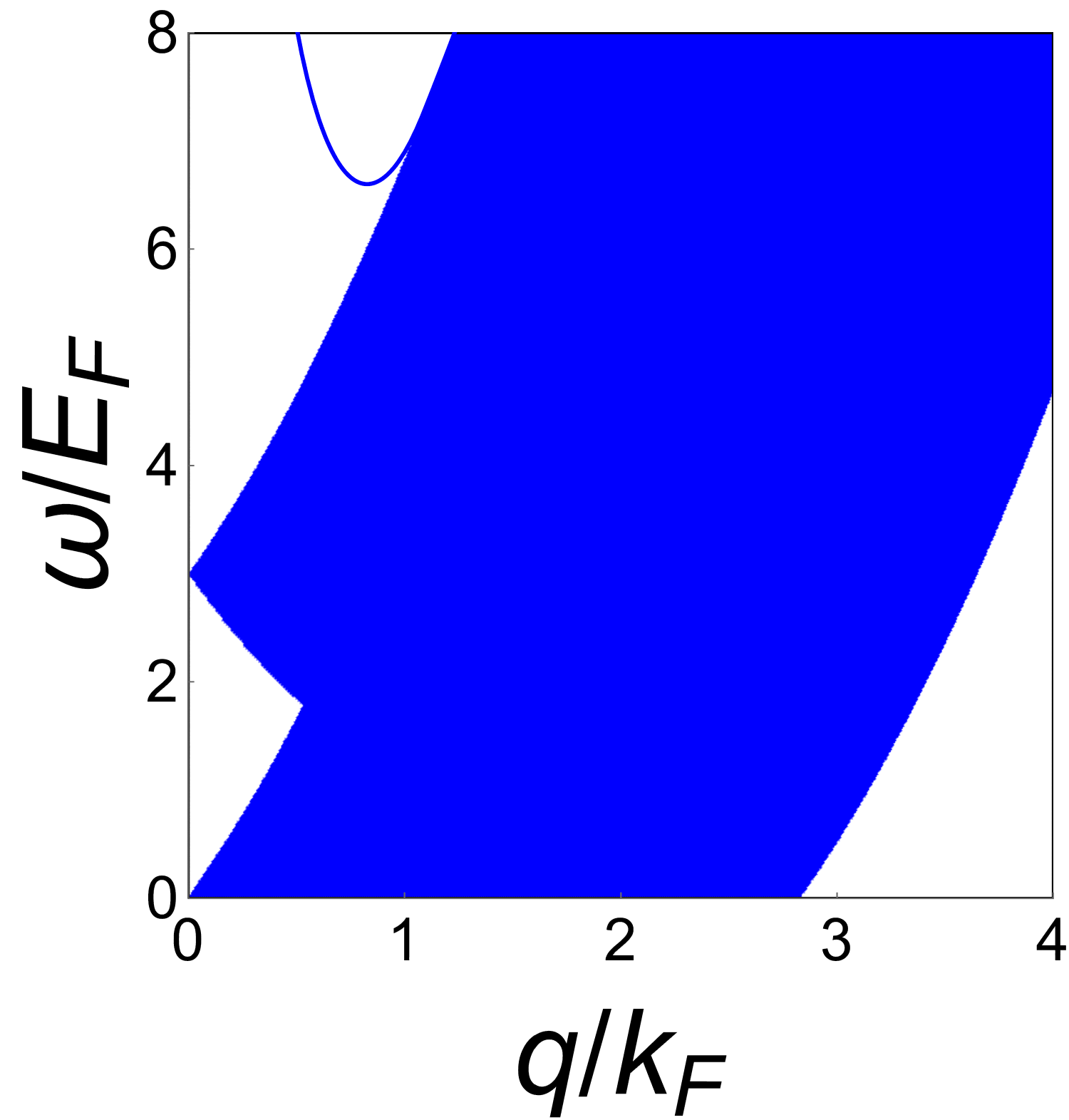}\\ %
\caption{\label{fig2} Collective modes and particle-hole continua for the CFL$-$CFL (left) and CFL$-{\overline {\rm CFL}}$ (right) systems in the $\rho^+$ (top) and $\rho^-$ (bottom) sectors, for a composite fermion exciton condensate with order parameter $\Phi/E_F = 1.5$. For the CFL$-$CFL case the $\rho^+$ sector involves only intraband and the $\rho^-$ sector only interband particle-hole excitations, so the continuum is gapless in the former and gapped in the latter.   For the CFL$-{\overline {\rm CFL}}$ case both kinds of excitations enter each sector and both continua are gapless.}
\end{figure}

The functions ${\cal K}_{00}^{\pm}({\bf q},i\omega;\Phi)$ and ${\cal K}_{11}^{\pm}({\bf q},i\omega;\Phi)$ appearing in the expression for ${{\cal D}^\pm}^{-1}$ are the bare imaginary time density and transverse-current response functions which, in the presence of $\Phi$, are given by 
\begin{eqnarray}
{\cal K}^\pm_{\mu\nu}({\bf q},i\omega;\Phi) = \Pi^\pm_{\mu\nu}({\bf q},i\omega;\Phi) - \delta_{\mu,1}\delta_{\nu,1} \frac{n}{m^*},\label{kpm}
\end{eqnarray}
where $n= k_F^2/(4\pi)$ is the electron density per layer,
\begin{eqnarray}
\Pi^{+}_{\mu\nu}({\bf q},i\omega;\Phi) = \frac{1}{2} \left(\Pi^{SS}_{\mu\nu}({\bf q},i\omega;\Phi) +
\Pi^{AA}_{\mu\nu}({\bf q},i\omega;\Phi)\right),\nonumber\\
\label{pi+}
\end{eqnarray}
and
\begin{eqnarray}
\Pi^{-}_{\mu\nu}({\bf q},i\omega;\Phi)  = \frac{1}{2} \left(\Pi^{SA}_{\mu\nu}({\bf q},i\omega;\Phi) + \Pi^{AS}_{\mu\nu}({\bf q},i\omega;\Phi)\right),\nonumber\\
\label{pi-}
\end{eqnarray}
where
\begin{eqnarray}
\Pi^{\alpha\beta}_{00}({\bf q},i\omega;\Phi) = \int \frac{d^2k}{(2\pi)^2} 
\frac{f({\cal E}^\alpha_{{\bf k} + {\bf q}}) - f({\cal E}^\beta_{\bf k})}{i\omega - {\cal E}^\alpha_{{\bf k} + {\bf q}} + {\cal E}^\beta_{\bf k}},
\label{pi00}
\end{eqnarray}
\begin{eqnarray}
\Pi^{\alpha\beta}_{11}({\bf q},i\omega;\Phi) = \int \frac{d^2k}{(2\pi)^2} 
\left(\frac{\hat{\bf q}\times {\bf k}}{m^*}\right)^2
\frac{f({\cal E}^\alpha_{{\bf k} + {\bf q}}) - f({\cal E}^\beta_{\bf k})}{i\omega - {\cal E}^\alpha_{{\bf k} + {\bf q}} + {\cal E}^\beta_{\bf k}},\nonumber\\
\label{pi11}
\end{eqnarray}
$\Pi^{\alpha\beta}_{10} = \Pi^{\alpha\beta}_{01} = 0$, the indices $\alpha$ and $\beta$ are either $S$ or $A$, $f$ is the Fermi function, and ${\cal E}^S_{\bf k}$ and ${\cal E}^A_{\bf k}$ are given in (\ref{disp}). The integrals (\ref{pi00}) and (\ref{pi11}) can be performed analytically when $T=0$ (see the Appendix of \cite{cipri14}).  

\begin{figure}[t]
\centerline{\hspace{.34in}CFL$-$CFL\hspace{.85in}CFL$-{\overline{\rm CFL}}$}
\begin{picture}(0,0)           
    \put(0,32){\rotatebox{90}{$\rho^+$ SECTOR}}
   \put(0,-72){\rotatebox{90}{$\rho^-$ SECTOR}}%
  \end{picture} 
\centering      ~~~\includegraphics[width=1.3in]{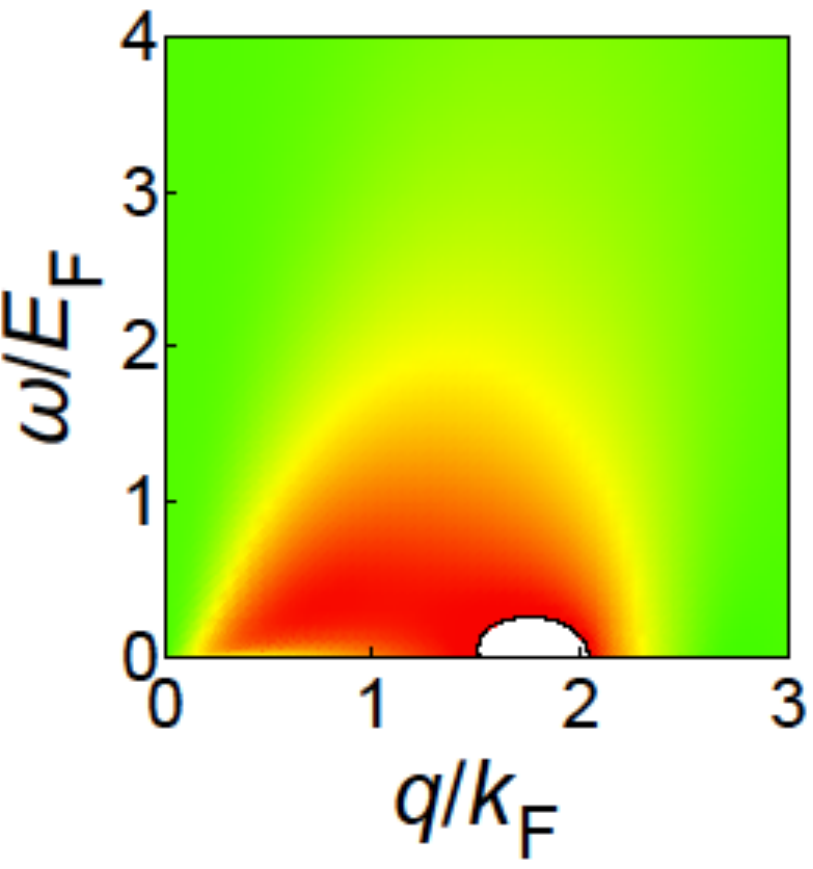}~~
    \includegraphics[width=1.3in]{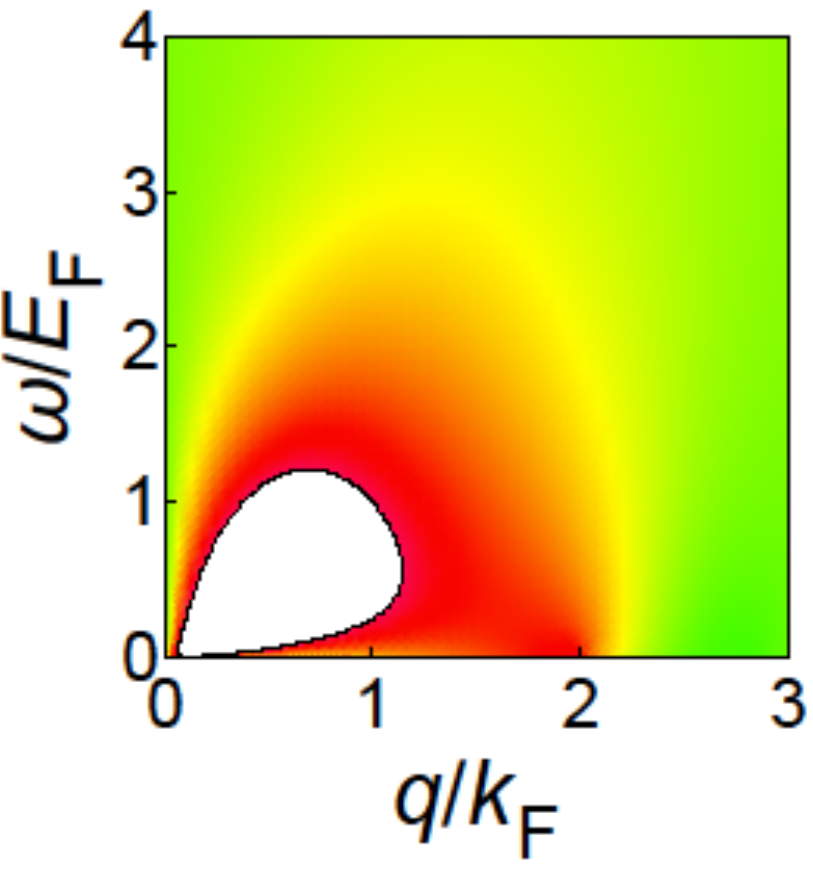}\\
~~~\includegraphics[width=1.3in]{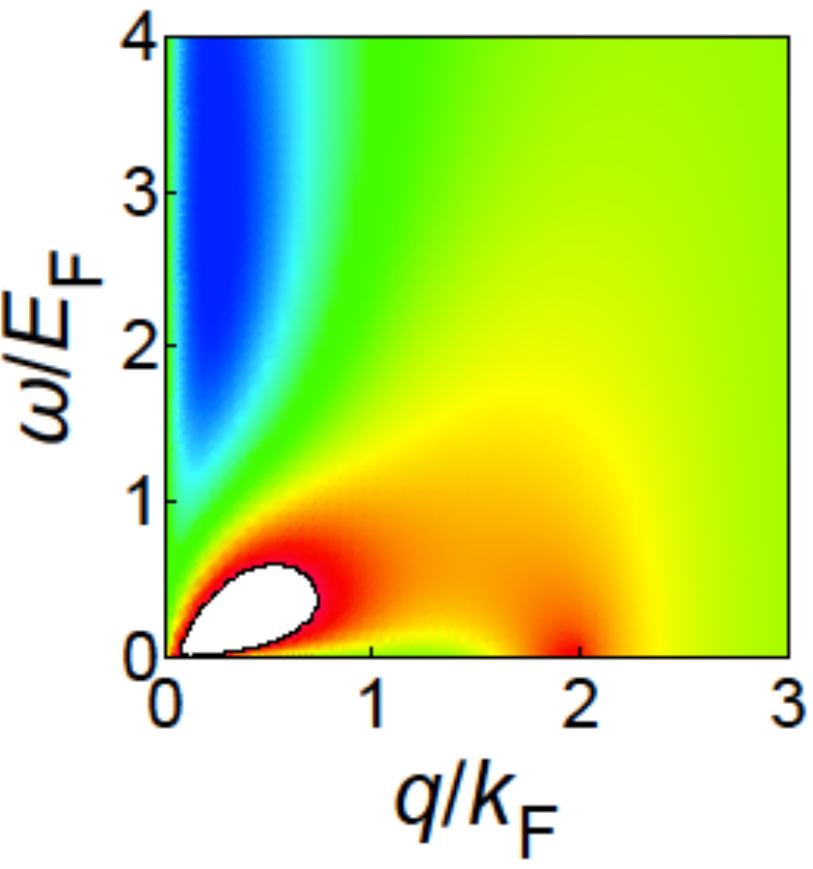}~~
    \includegraphics[width=1.3in]{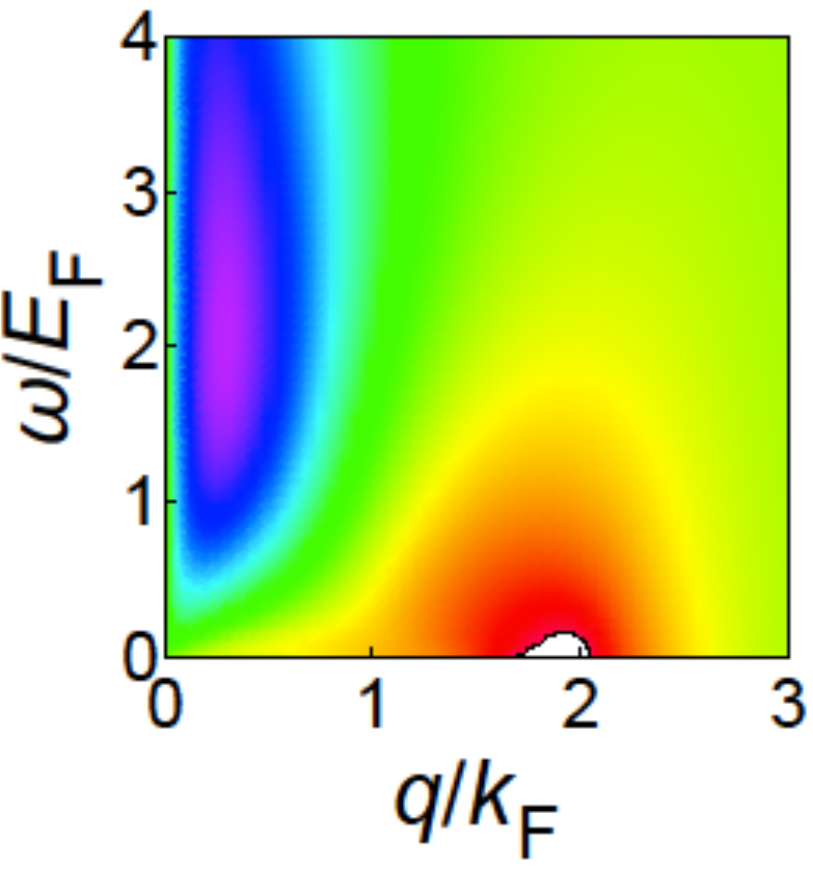}\\    \hspace{.3in} $\frac{q}{k_F} \ln \frac{\det {\cal D}^{-1}(q,i\omega;\Phi)}{\det {\cal D}^{-1}(q,i\omega;0)}$\\
   \hspace{.2in}\includegraphics[width=2in]{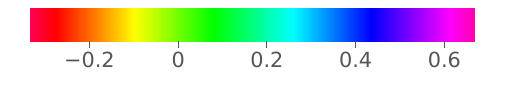}
\caption{\label{fig3} Density plot of the integrand in the expression for the correlation energy (\ref{RPA_integral}) as a function of $q$ and (imaginary) $\omega$ from the $\rho^+$ (top) and $\rho^-$ (bottom) sectors for the CFL$-$CFL (left) and CFL$-{\overline{\rm CFL}}$ (right) cases.  Results are shown for $\Phi/E_F = 1$; white regions lie below the scale.  In both cases, the energy cost from the $\rho^-$ sector comes primarily from the small $q$, high $\omega$ region, and corresponds to the diverging collective modes shown in Fig.~\ref{fig2}.  This region extends far above the range of $\omega$ shown, and most of the energy cost comes from $\omega > 4E_F$.}
\end{figure}

\section{Results}

The action (\ref{RPA_action}) allows us to investigate the effect of the order parameter $\Phi$ on the collective modes of the system, shown in Fig.~\ref{fig2}.  The modes naturally decouple into the $\rho^+$ and $\rho^-$ sectors and their dispersions can be found by determining the poles of the gauge field propagators after analytic continuation to the real frequency axis.  These poles occur when the determinant of ${D^{\pm}}^{-1} ({\bf q},\omega;\Phi) \equiv {\cal D^{\pm}}^{-1}({\bf q},i\omega \rightarrow \omega + i\epsilon;\Phi)$ vanishes, and so can be found by solving the equation
\begin{eqnarray}
\det {D^{\pm}}^{-1} = K_{00}^\pm({\bf q},\omega;\Phi) K_{11}^{\pm/\mp}({\bf q},\omega;\Phi) - \frac{q^2}{(2\pi\lambda)^2} = 0,\nonumber\\
\label{collective}
\end{eqnarray}
in the $\rho^+$ and $\rho^-$ sectors. Here $K_{00}^\pm({\bf q},\omega;\Phi) = {\cal K}_{00}^\pm({\bf q},i\omega \rightarrow \omega+i\epsilon;\Phi)$ and $K_{11}^\pm({\bf q},\omega;\Phi) = {\cal K}_{11}^\pm({\bf q},i\omega \rightarrow \omega+i\epsilon;\Phi)$ are, respectively, the analytically continued bare density and transverse-current response functions in these two sectors.

For $\Phi = 0$ in the $q \ll k_F$, $\omega \gg k_F q/m^*$ limit, $K_{00}^- \simeq -E_F/(2\pi) (q^2/\omega^2)$ and $K_{11}^{\pm} \simeq - E_F/(2\pi)$, resulting in a collective mode which, for $q \ll k_F$, is $\omega \simeq \lambda E_F$.  This can be viewed as the out-of-phase Kohn mode which, for the case $\Phi = 0$ and decoupled layers, follows from Kohn's theorem \cite{kohn61} given translation symmetry of the two layers separately.  Here $m^*$ is the effective mass set by the Coulomb repulsion within each layer, while in the physical system Kohn's theorem involves the bare band mass, a known shortcoming of the RPA treatment.  The interpretation of such modes is therefore subtle, and here, as in \cite{cipri14}, we simply present the results of the model within our approximation.  When $\Phi>0$ and $k_F q/m^* \ll \Phi$ the out-of-phase density response is $K_{00}^- \simeq -(2m^*/\pi)(\Phi^2/\omega^2)$ for $\Phi < E_F$ and $K_{00}^- \simeq -(2m^*/\pi)(\Phi E_F/\omega^2)$ for $\Phi > E_F$, when $\omega \gg \Phi$, leading, for both flux attachment schemes, to a collective mode with an unusual dispersion, which, as found for the CFL$-$CFL case in \cite{cipri14}, diverges as $q \rightarrow 0$ (see Fig.~\ref{fig2}), with
\begin{equation}
{\omega}^2 \simeq 2 \lambda^2 \Phi^2 \frac{k_F^2}{q^2},\ \ \Phi < E_F,\ \ \omega^2 \simeq
2\lambda^2\Phi E_F\frac{k_F^2}{q^2},\ \ \Phi > E_F.
\label{wo2}
\end{equation}
This divergence, and the energy cost associated with it below, are consequences of holding the phase of $\Phi$ fixed (see Sec.~\ref{sec:disc}).

At the level of this calculation, the difference between the CFL$-$CFL and CFL$-{\overline{\rm CFL}}$ cases is that they split into sectors differently.  The flux attachment couples the in-phase density to $a_1^+$ for CFL$-$CFL and to $a_1^-$ for CFL$-{\overline{\rm CFL}}$.  This is why, for $\Phi > E_F$, the $\rho^+$ sector has two modes for CFL$-{\overline{\rm CFL}}$ rather than the one (the Kohn mode) for CFL$-$CFL (see Fig.~\ref{fig2}).  For CFL$-$CFL the two components see the same magnetic field, and an in-phase density oscillation involves only the total current.  This current is unaffected by the coupling between the components, and Kohn's theorem ensures a single mode for any $\Phi$.  For CFL$-{\overline{\rm CFL}}$ the two components see opposite magnetic fields, and the same oscillation drives an out-of-phase transverse current.  This current is unaffected only when the components are decoupled, as here for $\Phi = 0$, where Kohn's theorem, applied separately to the two components, again ensures a single mode.  When $\Phi \ne 0$ it excites composite fermions across the $2\Phi$ interband transition from the $S$ to the $A$ band, and for $\Phi > E_F$ this leads to a second mode.  For $q \rightarrow 0$ the two modes are the solutions of
\begin{equation}
\omega^2 \left(\omega^2 - 4\Phi^2\right) = \lambda^2 E_F^2 \left[\omega^2 - 4\Phi\left(\Phi - E_F\right)\right],\ \ \Phi > E_F,
\label{inphase}
\end{equation}
while for $\Phi < E_F$ there is a single mode with $\omega^2 = \lambda^2 E_F^2 + 4\Phi^2$.  The second mode starts from $\omega = 0$ at $\Phi = E_F$.  For CFL$-$CFL the out-of-phase transverse current is in the $\rho^-$ sector, and the corresponding mode appears there.  While the frequencies of these modes are subject to the effective mass issue noted above, the difference in their number reflects which current the density fluctuations drive, and we expect it to be more general.  The $\rho^+$ modes, indeed the entire $\rho^+$ sector, would, at the level of Gaussian fluctuations, be unaffected if the phase of $\Phi$ were allowed to fluctuate, since these phase fluctuations couple only to $a_0^-$.  This is to be contrasted with the $1/q$ mode, which in both cases does involve $a_0^-$.

\begin{figure}[t]
\vspace*{12pt}
\centerline{
\begin{picture}(0,0)
    \put(46,91) {CFL$-$CFL\hskip 80pt CFL$-{\overline{\rm CFL}}$}              
  \end{picture}%
\includegraphics[width=1.65in]{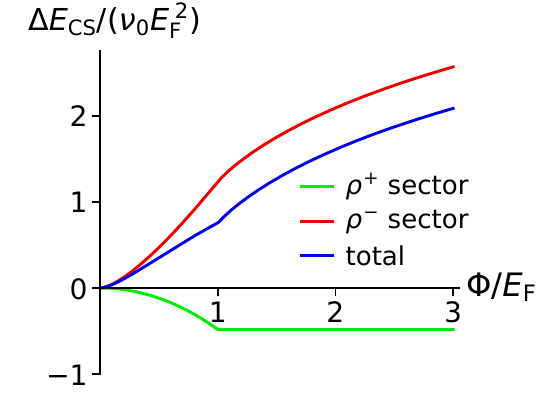}~
\includegraphics[width=1.65in]{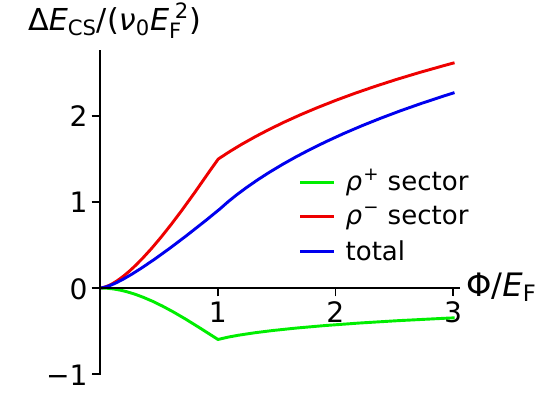}}
\caption{\label{fig4} Gauge fluctuation contributions to the energy cost for exciton condensation of composite fermions, calculated in the Coulomb gauge with the phase of $\Phi$ held fixed.  The energy cost is plotted vs $\Phi$ for the CFL$-$CFL (left) and CFL$-{\overline{\rm CFL}}$ (right) cases, showing the separate contributions from the $\rho^+$ and $\rho^-$ sectors, as well as their sum.  The author's results, recomputed to convergence and plotted with code written by Claude (see AI Use Disclosure).}
\end{figure}

If the gauge fields are integrated out of (\ref{RPA_action}), the $T \rightarrow 0$ limit of the free energy is the contribution to the energy density of the in-phase and out-of-phase gauge fluctuations, 
\begin{eqnarray}
E_{CS}^{\pm}(\Phi) &=& \frac{1}{2} \int_{-\infty}^\infty \frac{d\omega}{2\pi} \int \frac{d^2 q}{(2\pi)^2} \ln \det {{\cal D}^\pm}^{-1}({\bf q},i\omega;\Phi).\nonumber\\
\label{ECS}
\end{eqnarray}
The change in energy density due to introducing the order parameter, $\Delta E_{CS}^{\pm}(\Phi) = E_{CS}^{\pm}(\Phi) - E_{CS}^\pm(0)$, can then be expressed as
\begin{equation}
\frac{\Delta E_{CS}^{\pm}(\Phi)}{\nu_0 E_F^2} = \frac{1}{\pi}\int_{0}^\infty d\bar\omega \int_0^\infty \bar q d \bar q 
\ln\frac{\det {{\cal D}^\pm}^{-1}(q,i\omega;\Phi)}{\det {{\cal D}^\pm}^{-1}(q,i\omega;0)},
\label{RPA_integral}
\end{equation} 
where $\bar q = q/k_F$ and $\bar\omega = \omega/E_F$.  Using the analytic expressions for ${\cal K}^\pm_{00}$ and ${\cal K}^\pm_{11}$ given in Eqs.~(A1)--(A10) of \cite{cipri14} (where the first term in the denominator of (A6) should read $\gamma$), we need only numerically perform a single two-dimensional integral to determine $\Delta E^+_{CS}(\Phi)$ or $\Delta E^-_{CS}(\Phi)$ for a given value of $\Phi$ and $\lambda$.  The frequency integral converges slowly because of the diverging mode (\ref{wo2}), and is carried to infinity in the results of Fig.~\ref{fig4}.  All results shown in Figs.~\ref{fig2}--\ref{fig4} are for $\lambda = 2$.

The integrands in (\ref{RPA_integral}) are shown as functions of $q$ and imaginary $\omega$ in the density plots in Fig.~\ref{fig3} for both the CFL$-$CFL and CFL$-{\overline{\rm CFL}}$ cases.  The two cases differ at the lowest frequencies, where the integrand in the $\rho^+$ sector of one case resembles that in the $\rho^-$ sector of the other, but they share the feature that dominates the energy.  The dominant energy cost comes from the $\rho^-$ sectors in both cases, and is associated with the diverging collective mode at high frequencies and long wavelengths, reflected in the behavior of the integrand in this limit.  This contribution is singular and leads to a similar energy cost in both cases.  In fact the leading singular term at small $\Phi$, $\Delta E_{CS}^- \simeq \lambda \nu_0 \Phi^2 \left|\ln (\Phi/E_F)\right|$ \cite{cipri14} (see Appendix \ref{appB}), is the same in the two cases, and the total gauge fluctuation energies, summed over the two sectors, differ only at order $\Phi^4 \left|\ln (\Phi/E_F)\right|$ (see Sec.~\ref{sec:disc}).

Figure \ref{fig4} shows the gauge field contributions to the energy for the CFL$-$CFL and CFL$-{\overline{\rm CFL}}$ cases.  In both cases, the $\rho^-$ sector leads to a strong energy cost associated with the diverging long wavelength collective mode.  The $\rho^+$ sector, again in both cases, favors the formation of the composite fermion exciton condensate.  However, this favoring contribution is not singular; it is quadratic in $\Phi$ for small $\Phi$, and is dominated by the $\rho^-$ energy cost for small $\Phi$.  While this result shows that, with the phase of $\Phi$ held fixed, gauge fluctuations do not favor exciton condensation of composite fermions, as already shown in the CFL$-$CFL case in \cite{cipri14}, the effect is not as strong as the suppression of pairing by gauge fluctuations in the single-component case \cite{bonesteel99, metlitski15}.  When this energy cost is added to the mean-field energy (\ref{estoner}), its effect is quantitative: the required interaction strength, which unlike the pairing case was already finite in the absence of gauge fluctuations, increases by a factor of roughly three, from $g_c = 1$ to $g_c \simeq 2.9$ in the CFL$-$CFL case, in agreement with \cite{cipri14}, and to $g_c \simeq 3.2$ in the CFL$-{\overline{\rm CFL}}$ case.  Here $g_c$ is the value of $g$ at which the minimum of the total energy, the sum of (\ref{estoner}) and the two contributions shown in Fig.~\ref{fig4}, jumps from $\Phi = 0$ to a nonzero value, which with gauge fluctuations included is somewhat above $2E_F$.  As discussed below, these values are results of the frozen-phase calculation in the Coulomb gauge and not estimates of the physical critical couplings.  We use them only to compare the two cases.

\section{Discussion}\label{sec:disc}

In the above, we have compared the RPA treatment of the energy cost of introducing an excitonic order parameter $\Phi$, with its phase fixed and for a particular gauge choice, for both the CFL$-$CFL and CFL$-{\overline{\rm CFL}}$ cases.  While this approximation is not controlled, and in the $\rho^-$ sector not gauge invariant, it does allow a direct comparison of the effect of gauge fluctuations in the two cases.  The first observation is that, within this approximation, the results are qualitatively similar; the gauge fluctuations can shift $g_c$, and change the nature of the transition \cite{cipri14}, but do not eliminate the exciton instability.  The energies themselves are also close.  This can be seen directly by subtracting the product $\det {{\cal D}^+}^{-1} \det {{\cal D}^-}^{-1}$ for CFL$-{\overline{\rm CFL}}$ from that for CFL$-$CFL to obtain
\begin{equation}
-\frac{q^2}{(2\pi\lambda)^2} \left({\cal K}_{00}^+ - {\cal K}_{00}^-\right)\left({\cal K}_{11}^+ - {\cal K}_{11}^-\right).
\label{difference}
\end{equation}
This difference is the product of two differences between the in-phase and out-of-phase response functions, both of which vanish when $\Phi = 0$ and are even in $\Phi$, and is thus of order $\Phi^4$.  As a result the sums $\Delta E_{CS}^+ + \Delta E_{CS}^-$ for the two cases differ only at order $\Phi^4 \left|\ln (\Phi/E_F)\right|$, the logarithm coming from small $q$, where the expansion in powers of $\Phi k_F/(E_F q)$ fails.  We find numerically that they differ by at most 19\% of the CFL$-$CFL value, near $\Phi = E_F$.  This similarity is in contrast to the effect of gauge fluctuations on the interlayer pairing channel, where there is a significant difference between the singular enhancement of pairing in the CFL$-$CFL case \cite{bonesteel93,bonesteel96,deng24} and the suppression of this pairing in the CFL$-{\overline{\rm CFL}}$ case \cite{zhang18,zhang24,shi24}.  Given that such pairing is suppressed in the CFL$-{\overline{\rm CFL}}$ case, this result is consistent with the speculation that a composite fermion exciton condensate may be realizable in such systems, as opposed to the CFL$-$CFL case in which pairing dominates, leading to the Halperin (1,1,1) state \cite{Sodemann17} at small layer spacing.

The second observation concerns the origin of the singular energy cost that appears in both the CFL$-$CFL and CFL$-{\overline{\rm CFL}}$ cases, due to $\Delta E_{CS}^-$, and its lack of gauge invariance.  In the calculations presented here, following \cite{cipri14}, we have taken the order parameter $\Phi$ to be real and uniform while treating the gauge fields in the Coulomb gauge.  However, $\Phi$ is charged under the out-of-phase gauge field $a^-_\mu$, since under independent gauge transformations in the two layers its phase changes.  Fixing the phase of $\Phi$ in addition to fixing the Coulomb gauge is therefore not a gauge-invariant procedure, and the fluctuations of the phase of $\Phi$ needed to restore gauge invariance, as in the theory of superconductivity \cite{anderson58_rpa,nambu60_gauge}, have not been included.  The consequences of this can be stated precisely.  The interactions conserve the difference in the number of particles in the two layers, $N^- = N_\uparrow - N_\downarrow$, so the exact counterpart of the out-of-phase density response $K_{00}^-$ must vanish as $q \rightarrow 0$ at nonzero frequency.  When $\Phi$ is held fixed it acts as an interlayer tunneling term and violates this conservation law, and it is the resulting nonzero value of $K_{00}^-$ at $q = 0$ which produces the diverging collective mode (\ref{wo2}).  The Chern-Simons term makes the calculation particularly sensitive to this violation, because at high frequencies it leads to an effective density interaction proportional to $1/q^2$, which turns a nonzero $K_{00}^-$ at $q = 0$ into a divergent mode frequency.  This divergence is therefore not a property of the condensed state, and the nonanalytic energy cost, which was shown in \cite{cipri14} to be the zero-point energy of the mode (see Appendix B), is tied to the frozen-phase approximation.  The singular energy cost found here is thus a consequence of a procedure which is not gauge invariant, and since it dominates the energy at small $\Phi$, it shows how important gauge invariance is in this system.  The lower out-of-phase mode for CFL$-$CFL, which is gapless for $\Phi < E_F$ \cite{cipri14} and gapped for $\Phi > E_F$ (see Fig.~\ref{fig2}), also relies on the nonzero value of $K_{00}^-$ at $q = 0$.  Because the phase is held fixed, which overestimates $K_{00}^-$ at long wavelengths, the contribution of the $\rho^-$ sector, both here and in \cite{cipri14}, and with it the net effect of gauge fluctuations, is not gauge invariant, and so not determined by this calculation.  The discontinuous opening of the gaps to out-of-phase excitations at the transition, found in \cite{cipri14}, also rests on this contribution.

By contrast, at the level of Gaussian fluctuations the phase of $\Phi$ mixes only with $a_0^-$.  The $\rho^+$ sector is therefore not affected by restoring gauge invariance, including its collective modes and its contribution to the energy, which favors exciton condensation in both cases.  We also expect the energies of the two cases to remain close, since (\ref{difference}) holds for any ${\cal K}_{00}^-$, and ${\cal K}_{00}^-$ still reduces to ${\cal K}_{00}^+$ at $\Phi = 0$ when phase fluctuations are included.  For the CFL$-{\overline{\rm CFL}}$ case, Shi {\it et al.}~\cite{shi24}, who include the fluctuations of $\Phi$ in a controlled expansion, find that the transition can be continuous.  A gauge-invariant treatment of both cases, at the level of Gaussian fluctuations, will be presented elsewhere \cite{ramkumar_inprep}.

To conclude, the effect of gauge fluctuations on the formation of an exciton condensate of composite fermions in the CFL$-$CFL and CFL$-{\overline{\rm CFL}}$ cases has been studied on an equal footing within the Halperin-Lee-Read RPA-level description of these two systems.  The results show that unlike for interlayer pairing of composite fermions, for which there is a drastic difference between these two cases, here in both cases the effect of gauge fluctuations is qualitatively the same, although the collective modes differ, with two modes rather than one in the gauge-invariant in-phase sector for CFL$-{\overline{\rm CFL}}$ when $\Phi > E_F$.  While in both cases the gauge fluctuations, with the phase of $\Phi$ held fixed, do not favor the formation of an exciton condensate of composite fermions,  the effect in this calculation is mainly to alter the interaction strength needed to drive the transition.  Since the competing pairing instability is suppressed for CFL$-{\overline{\rm CFL}}$, while the effect of gauge fluctuations on exciton condensation is similar in the two cases, these results are consistent with the CFL$-{\overline{\rm CFL}}$ case being a candidate for the formation of such an exotic state of matter.  As shown in \cite{cipri14}, the leading nonanalytic dependence of the energy on $\Phi$ is the zero-point energy of a single collective mode, whose frequency diverges at small $q$.  Here we have shown that this divergence, present in both cases, is an artifact of holding the phase of $\Phi$ fixed, for which $K_{00}^-$ has an unphysical nonzero limit as $q \rightarrow 0$.  This corrects the interpretation given in \cite{cipri14} of the singular energy cost as a physical effect.  With the phase of $\Phi$ held fixed the calculation is not gauge invariant, and the Chern-Simons term turns this into a singular energy cost.  To determine the net effect of gauge fluctuations, in either case, the phase must be allowed to fluctuate.  The results found here which do not depend on fixing the phase, those for the $\rho^+$ sector and the relation (\ref{difference}) between the two cases, provide a starting point for such a calculation.

\begin{acknowledgments}
The author thanks K.~Ramkumar and Phong V\~{o} Ti\ecircacute n for useful discussions.  This work was supported in part by the National High Magnetic Field Laboratory, which is supported by National Science Foundation Cooperative Agreement No. DMR-2128556 and the State of Florida.
\end{acknowledgments}

\section*{AI Use Disclosure}

The calculations reported here are the author's.  Discussions with Claude (Anthropic; Fable 5 to 5.2, Opus 5.6) contributed to the analysis of gauge invariance in Sec.~\ref{sec:disc}.  Claude was also used to check the calculations, search the literature, and help revise and extend the author's draft.  The integrals of Fig.~\ref{fig4} were first evaluated by the author in Mathematica.  Code written by Claude reproduces those results to within $0.001\,\nu_0 E_F^2$ with a frequency cutoff of about $400 E_F$, and was used to carry the frequency integral to infinity and to plot them.  GPT-6.3 Astra (OpenAI) commented on a draft.  The author directed and checked this work and takes full responsibility for the paper.

\appendix
\onecolumngrid

\section{Decoupling of the gauge fields}\label{appA}

Written in terms of $\psi_S$, $\psi_A$ and $a^\pm_\mu$, the Lagrangian (\ref{L0}) becomes
\begin{align}
\mathcal{L}_0 &= \overline{\psi}_S \left( \partial_\tau - \frac{i}{\sqrt{2}} a_0^+ - \frac{1}{2m^*} \mathbf{D}_+^2 + \frac{(\mathbf{a}^-)^2}{4m^*} \right) \psi_S \nonumber \\
&\quad + \overline{\psi}_A \left( \partial_\tau - \frac{i}{\sqrt{2}} a_0^+ - \frac{1}{2m^*} \mathbf{D}_+^2 + \frac{(\mathbf{a}^-)^2}{4m^*} \right) \psi_A \nonumber \\
&\quad - \frac{i}{\sqrt{2}} \overline{\psi}_S \left( a_0^- - \frac{1}{2m^*} \left[ \mathbf{a}^- \cdot \mathbf{D}_+ + \mathbf{D}_+ \cdot \mathbf{a}^- \right] \right) \psi_A + (S \leftrightarrow A),
\end{align}
where $\mathbf{D}_+ = \nabla - i \mathbf{a}^+/\sqrt{2}$.

This form shows that both $\psi_S$ and $\psi_A$ couple to the in-phase gauge field $a_\mu^+$, while the out-of-phase field $a_\mu^-$ introduces mixing between them.  When the fermions are integrated out for fixed $\Phi$, the response to $a^+_\mu$ therefore involves only the intraband bubbles in (\ref{pi+}), the response to $a^-_\mu$ only the interband bubbles in (\ref{pi-}), and there is no term coupling $a^+_\mu$ to $a^-_\mu$.

The two flux attachment schemes differ only in the Chern-Simons term (\ref{LCS}).  In terms of $a^\pm_\mu$ this term is
\begin{align}
\mathcal{L}^+_{CS} &= \frac{i}{2\pi\lambda} \left( a_0^+ b^+ + a_0^- b^- \right), \\
\mathcal{L}^-_{CS} &= \frac{i}{2\pi\lambda} \left( a_0^+ b^- + a_0^- b^+ \right),
\end{align}
where $b^\pm = \hat{\mathbf{z}} \cdot (\nabla \times \mathbf{a}^\pm)$, and the terms involving $\mathbf{A}_{ext}$, which are the same in both cases and cancel the contribution of the mean density, are not shown.  In the Coulomb gauge $b^\pm$ involves only the transverse component $a_1^\pm$.  Thus for the CFL$-$CFL case the Chern-Simons term couples $a_0^\pm$ to $a_1^\pm$, while for the CFL$-{\overline{\rm CFL}}$ case it couples $a_0^\pm$ to $a_1^\mp$.  Together with the fermion response described above, this gives the two decoupled $2 \times 2$ sectors of (\ref{RPA_action}).

\section{Singular dependence of $\Delta E_{CS}^-$ on $\Phi$}\label{appB}

For completeness, we review here the calculation in \cite{cipri14}, which shows the connection between the diverging mode (\ref{wo2}) in the $\rho^-$ sector and the leading nonanalytic term in $\Delta E_{CS}^-$.  It applies equally well to the CFL$-$CFL case, discussed in \cite{cipri14}, and the CFL$-{\overline{\rm CFL}}$ case.  If the integrand of (\ref{RPA_integral}) is expanded to second order in $\Phi$, the coefficient of the $O(\Phi^2)$ term in $\Delta E_{CS}^-$ diverges at small $q$, and so $\Delta E_{CS}^-$ is not analytic in $\Phi$.  The leading nonanalytic behavior comes from $q$ less than a cutoff $q_c$, the rest contributing only at $O(\Phi^2)$.  Expanding the argument of the logarithm, rather than the integrand, to second order in $\Phi$ and in powers of $q$ then gives, with $\bar\Phi = \Phi/E_F$,
\begin{eqnarray}
\frac{\Delta E^{-}_{CS}(\Phi)}{\nu_0 E_F^2}
&\simeq& \frac{1}{\pi} \int_0^\infty d\bar\omega \int_0^{q_c} \bar q d\bar q  
\ln\left(1+ \frac{2\lambda^2}{\lambda^2 + {\bar \omega}^2} \frac{\bar\Phi^2}{{\bar q}^2}\right). \label{deltaecs_approx}
\end{eqnarray}
Integrating over $\bar \omega$ yields
\begin{eqnarray}
\frac{\Delta E^{-}_{CS}(\Phi)}
{\nu_0 E_F^2} &\simeq& \int_0^{q_c}  {\bar q} d {\bar q} \left(\left(\frac{2 \lambda^2 {\bar \Phi}^2}{{\bar q}^2} + \lambda^2 \right)^{1/2} - \lambda\right),\label{zpe} 
\end{eqnarray}
which is the difference in the zero-point energies of the out-of-phase mode for $\Phi \ne 0$ and $\Phi = 0$.  To leading logarithmic accuracy the $\bar q$ integration gives
\begin{eqnarray}
\frac{\Delta E^{-}_{CS}(\Phi)}{\nu_0 E_F^2} &\simeq& \lambda~ \frac{\Phi^2}{E_F^2} \left|\ln \frac{\Phi}{E_F}\right|,\label{DECSM}
\end{eqnarray}
which is asymptotically exact in the $\Phi \rightarrow 0$ limit for all values of $\lambda$. As noted in \cite{cipri14}, with the phase of $\Phi$ held fixed, this singular energy cost dominates the total energy for small enough $\Phi$, for any value of the coupling constant $g$, and it grows with $\lambda$.  If ${\cal K}_{00}^-$ vanishes as $q^2$, as conservation of $N^-$ requires, the $1/q^2$ in (\ref{deltaecs_approx}) and this logarithm are absent.

\twocolumngrid
\bibliography{references}%

\end{document}